\documentclass[a4paper,11pt]{article}
\usepackage{pos}
\usepackage{natbib}

\title{To Precision PMNS Measurements and Beyond: the status and prospects of long-baseline neutrino oscillation experiments}
\ShortTitle{The status and prospects of long-baseline neutrino oscillation experiments}

\author*[a]{Stephen Dolan}

\affiliation[a]{CERN,\\
  1 Espl. des Particules, 1211 Meyrin, Switzerland}

\emailAdd{stephen.joseph.dolan@cern.ch}

\abstract{Accelerator-based long-baseline experiments now constrain most of the PMNS neutrino oscillation parameters at the few-percent level, leaving the CP-violating phase $\delta_{CP}$ and the neutrino mass ordering as the principal unknowns. This contribution reviews the status of these measurements from T2K and NOvA, and their complementarity with reactor and atmospheric neutrino experiments, before turning to the prospects of Hyper-Kamiokande and DUNE. The physics motivating their precision goals is discussed, alongside the opportunity their statistics present to infer neutrino oscillation probabilities directly and thereby test the three-flavour neutrino mixing paradigm. The systematic uncertainties faced by this programme, dominated by neutrino interaction modelling, are also discussed.}

\FullConference{43rd International Conference on High Energy Physics (ICHEP 2026)\\
30 July to 5 August, 2026\\
Natal, Brazil\\}

\begin{document}
\maketitle

\section{Introduction}
\label{sec:intro}
 
Neutrino oscillation is the phenomenon in which neutrinos and antineutrinos produced with a definite \textit{flavour} have a nonzero probability of being observed with a different flavour after propagating some distance, $L$, with a probability that depends on both $L$ and the neutrino energy, $E_\nu$~\cite{ParticleDataGroup:2026mpi}.
It has been observed using neutrinos from solar, atmospheric, reactor and accelerator sources.
Accelerator-based sources offer a number of benefits for precision oscillation measurements: the baseline is fixed and known; the energy, direction and initial flavour composition of the beam can be controlled and relatively well understood; and the energies permit the observation of both $\nu_\mu\rightarrow\nu_\mu$ and $\nu_\mu\rightarrow\nu_e$ for neutrinos and antineutrinos.
This contribution reviews the status and prospects of the accelerator-based long-baseline (LBL) programme, comprising the currently operating T2K~\cite{T2K:2011qtm} and NOvA~\cite{NOvA:2007rmc} experiments and their next-generation successors, Hyper-Kamiokande (Hyper-K)~\cite{Hyper-Kamiokande:2018ofw} and DUNE~\cite{DUNE:2020ypp}.
 
Current measurements are well described by the Pontecorvo--Maki--Nakagawa--Sakata (PMNS) three-flavour mixing paradigm, in which the flavour states $\nu_\alpha$ ($\alpha = e, \mu, \tau$) and the mass states $\nu_i$ ($i = 1,2,3$) that propagate are related by a unitary $3\times3$ mixing matrix,\vspace{-5mm}

\begin{equation}
\small 
\begin{pmatrix} \nu_e \\ \nu_\mu \\ \nu_\tau \end{pmatrix} = U_{\mathrm{PMNS}} \begin{pmatrix} \nu_1 \\ \nu_2 \\ \nu_3 \end{pmatrix},
\quad
U_{\mathrm{PMNS}} =
\begin{pmatrix} 1 & 0 & 0 \\ 0 & c_{23} & s_{23} \\ 0 & -s_{23} & c_{23} \end{pmatrix}
\begin{pmatrix} c_{13} & 0 & s_{13}e^{-i\delta_{CP}} \\ 0 & 1 & 0 \\ -s_{13}e^{+i\delta_{CP}} & 0 & c_{13} \end{pmatrix}
\begin{pmatrix} c_{12} & s_{12} & 0 \\ -s_{12} & c_{12} & 0 \\ 0 & 0 & 1 \end{pmatrix},
\label{eq:pmns}
\end{equation}

\noindent where $s_{ij} \equiv \sin\theta_{ij}$, $c_{ij} \equiv \cos\theta_{ij}$, and $\delta_{CP}$ is the charge-parity (CP) violating phase.
The probability for a neutrino produced with flavour $\alpha$ to be observed with flavour $\beta$ then follows from the relative phases the mass states accumulate in flight,\vspace{-5mm}

\begin{equation}
\small 
P_{\alpha \to \beta} = \left| \langle \nu_\beta(t) | \nu_\alpha \rangle \right|^2 = \left| \sum_i U^{*}_{\alpha i} U_{\beta i} \, e^{-i m_i^2 L / 2E_\nu} \right|^2 ,
\label{eq:oscprob}
\end{equation}

\noindent where $m_i$ is the mass of $\nu_i$.
Oscillations are thereby governed by six parameters: three mixing angles; the CP-violating phase $\delta_{CP}$; two mass splittings $\Delta m^2_{ik} \equiv m_i^2 - m_k^2$, with the mass ordering given by the sign of $\Delta m^2_{32}$.
Crucially for what follows, Eq.~\ref{eq:oscprob} separates cleanly into a phase, controlled by the mass splittings and by $L/E_\nu$, and an amplitude, controlled by the elements of $U_{\mathrm{PMNS}}$.
 
\begin{figure}[t]
\vspace{-7mm}
\centering
\includegraphics[width=0.65\textwidth]{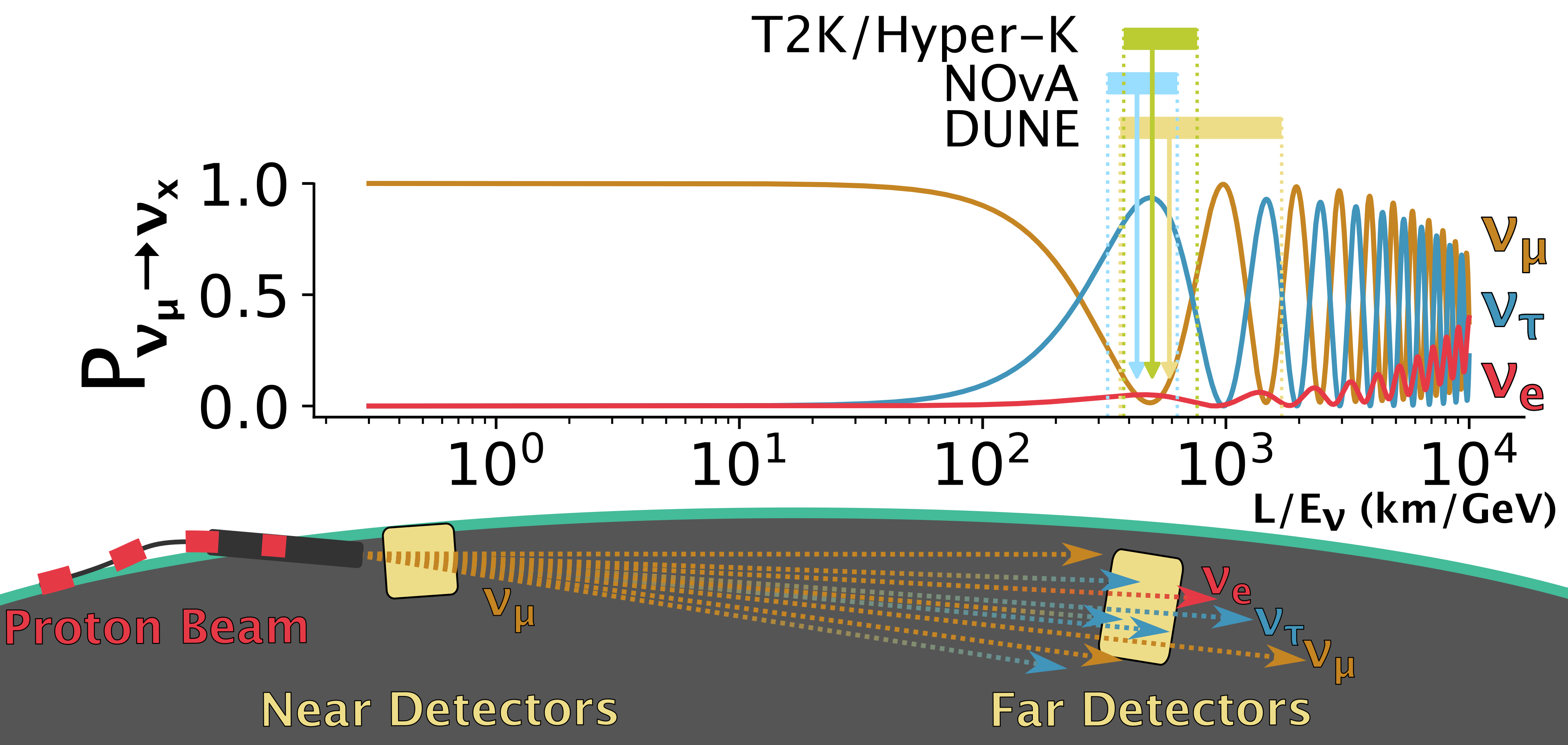}
\caption{A schematic of an LBL neutrino oscillation experiment. The probability for a muon neutrino to oscillate to a particular flavour is shown as a function of the distance travelled divided by the neutrino energy, $L/E_\nu$, calculated with the NuFit~5.2 best-fit parameter values~\cite{Esteban:2020cvm}. The span in $L/E_\nu$ covered by current and future experiments is indicated, where $L$ is fixed at the experiments' baseline and the full width at half maximum of $E_\nu$ is used. The flux peaks are marked by arrows. Reproduced from Ref.~\cite{Dolan:2026nlr}.}
\label{fig:lbl-schematic}
\end{figure}

All LBL experiments share a similar basic design, illustrated in Fig.~\ref{fig:lbl-schematic}.
A beam of $\mathcal{O}(10\text{--}100)$~GeV protons is impinged on a fixed target to produce a secondary beam of mesons, which is focused by magnetic horns and allowed to decay, yielding a beam of $\mathcal{O}(0.1\text{--}10)$~GeV neutrinos that is predominantly $\nu_\mu$ or $\bar\nu_\mu$ depending on the horn polarity.
That beam is then sampled twice: once at a near detector (ND) placed $\mathcal{O}(100)$~m from the target, before oscillations have developed; and again at a far detector (FD) $\mathcal{O}(100\text{--}1000)$~km downstream, where the flavour composition has been substantially modified.
Neglecting backgrounds, the event rates observed in the two detectors may be written as:

\begin{equation}
N^{\mathrm{ND}}_{\nu_\mu}(E_{\mathrm{rec}}) \propto \int \sigma(E_\nu) \, \Phi_\nu(E_\nu) \, \epsilon^{\mathrm{ND}}(E_\nu) \, S(E_{\mathrm{rec}},E_\nu) \, dE_\nu \, ,
\label{eq:ratesND}
\end{equation}
\begin{equation}
N^{\mathrm{FD}}_{\nu_\ell}(E_{\mathrm{rec}}) \propto \int P(\nu_\mu \to \nu_\ell)(E_\nu) \, \sigma(E_\nu) \, \Phi_\nu(E_\nu) \, \epsilon^{\mathrm{FD}}(E_\nu) \, S(E_{\mathrm{rec}},E_\nu) \, dE_\nu \, ,
\label{eq:ratesFD}
\end{equation}

\noindent where $\sigma$ is the neutrino--nucleus interaction cross section, $\Phi_\nu$ is the neutrino flux and $\epsilon$ is the detector efficiency. Importantly, neutrino energy is not directly observable and so the event rates are generally measured as a function of a proxy for neutrino energy reconstructed from the products of neutrino interactions ($E_{\mathrm{rec}}$) inside the detectors. The matrix $S$ translates between reconstructed and true neutrino energy and is dependent on both detector response and neutrino interaction physics. 
Whilst the unknown neutrino energy prevents direct cancellation of uncertainties, this setup permits the ND measurement to constrain the physics of $\sigma$, $\Phi$, $S$ and potentially $\epsilon$ to allow accurate inference of the oscillation probability, $P(\nu_\mu \to \nu_\ell)$, through the far detector measurement. 
 
From Eq.~\ref{eq:oscprob}, sensitivity to a given oscillation requires $L/E_\nu$ to be matched to the relevant mass splitting.
For the larger, ``atmospheric'' splitting, $|\Delta m^2_{32}| \approx 2.5 \times 10^{-3}$~eV$^2$~\cite{ParticleDataGroup:2026mpi}, this corresponds to $L/E_\nu \sim 500$~km/GeV.
The sensitivity to the mass ordering through the matter effect grows with $E_\nu$ and $L$.
Measuring the depth and position of the \textit{dip} in muon (anti)neutrino survival gives access to $|\Delta m^2_{32}|$ and $\theta_{23}$, whilst the normalisation and shape of electron (anti)neutrino appearance gives access to $\theta_{13}$ and $\theta_{23}$, and to $\delta_{CP}$ through the comparison of the two appearance channels.
Since appearance depends on $\sin^2\theta_{23}$ at leading order whereas muon (anti)neutrino survival depends on $\sin^2 2\theta_{23}$, the appearance channel additionally resolves the \textit{octant} of $\theta_{23}$.
In practice $\theta_{13}$ is constrained externally using the far more precise reactor measurements of $\bar\nu_e$ disappearance, which helps to break degeneracies with $\delta_{CP}$.

Current experiments constrain most of the neutrino oscillation parameters to a few-percent precision, with the exception of $\delta_{CP}$ and the neutrino mass ordering which remain comparably unknown. The latest measurements are described in Sec.~\ref{sec:current}. Two distinct arguments motivate pursuing these measurements to ever greater precision with Hyper-K and DUNE.
The first is that the parameter values themselves directly address two of the most significant unanswered questions in particle physics, the origin of the matter-antimatter asymmetry of the Universe and the physics of neutrino mass generation, whilst having important implications for cosmology. 
The second is that the next generation of experiments, with their one-to-two orders of magnitude increase in statistics, will be able to better infer $P(\nu_\mu \to \nu_\ell)$ as a function of $L/E_\nu$ precisely enough to search for deviations from the standard PMNS neutrino-mixing paradigm and to potentially characterise physics beyond it. Both are discussed in Sec.~\ref{sec:future}. Sec.~\ref{sec:syst} then reviews the size of systematic uncertainties relative to these precision goals.

\section{The current status of long-baseline oscillation measurements}
\label{sec:current}
 
\subsection{T2K and NOvA}
\label{sec:t2k-nova}
 
Two accelerator-based LBL experiments are currently taking data.
T2K uses the J-PARC neutrino beam and the Super-Kamiokande (SK) FD in Japan, whilst NOvA uses the NuMI beam at Fermilab and a segmented liquid scintillator FD in Ash River, Minnesota.
Both place their detectors off the beam axis in order to narrow the neutrino energy distribution and place their far detectors at a distance at which most muon neutrinos will have oscillated (the first oscillation maximum), but they differ substantially in the choices of baseline, beam energy and detector technology, as summarised in Tab.~\ref{tab:experiments}.

\begin{table}[t]
\centering
\small
\begin{tabular}{l|cc|cc}
\hline
 & \textbf{T2K} & \textbf{NOvA} & \textbf{Hyper-K} & \textbf{DUNE} \\
\hline
Baseline & 295~km & 810~km & 295~km & 1300~km \\
Peak neutrino energy & $\approx 0.6$~GeV & $\approx 1.9$~GeV & $\approx 0.6$~GeV & $\approx 2.2$~GeV \\
Flux width (FWHM) & $[0.4-0.8]$~GeV & $[1.3-2.5]$~GeV & $[0.4-0.8]$~GeV & $[0.8-3.5]$~GeV \\
FD technology & Water Cherenkov & Liq.\ scintillator & Water Cherenkov & Liquid argon TPC \\
FD fiducial mass & $\sim 23$~kt & $\sim 10$~kt & $\sim 190$~kt & $4 \times \sim 10$~kt \\
First beam & 2010 & 2014 & $\sim 2028$ & $\sim 2031$ \\
$N_{\nu_e + \bar\nu_e}$ & $\sim 120$ & $\sim 210$ & $\sim 4300$ & $\sim 4200$ \\
$N_{\nu_\mu + \bar\nu_\mu}$ & $\sim 460$ & $\sim 490$ & $\sim 21000$ & $\sim 23000$ \\
\hline
\end{tabular}
\caption{An overview of the beam and FD configurations of the current (left) and next generation (right) of LBL experiments, together with the approximate number of measured or ultimate projected events in electron-like and muon-like FD samples, summed over neutrino- and antineutrino-enhanced beam modes~\cite{DUNE:2020jqi, Hyper-Kamiokande:2025fci, Dolan:2026nlr, deBlas:2025gyz}.\vspace{-2mm}}
\label{tab:experiments}
\end{table}

\begin{figure}[t]
\vspace{-7mm}
\centering
\includegraphics[width=0.55\textwidth]{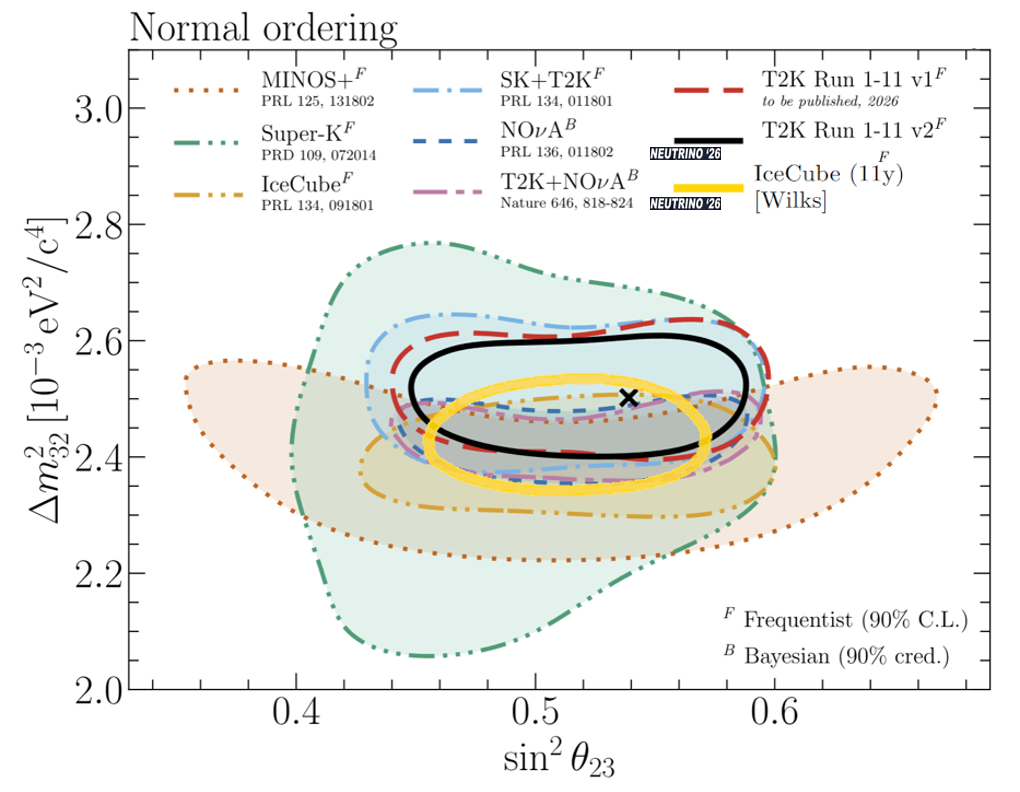}
\includegraphics[width=0.9\textwidth]{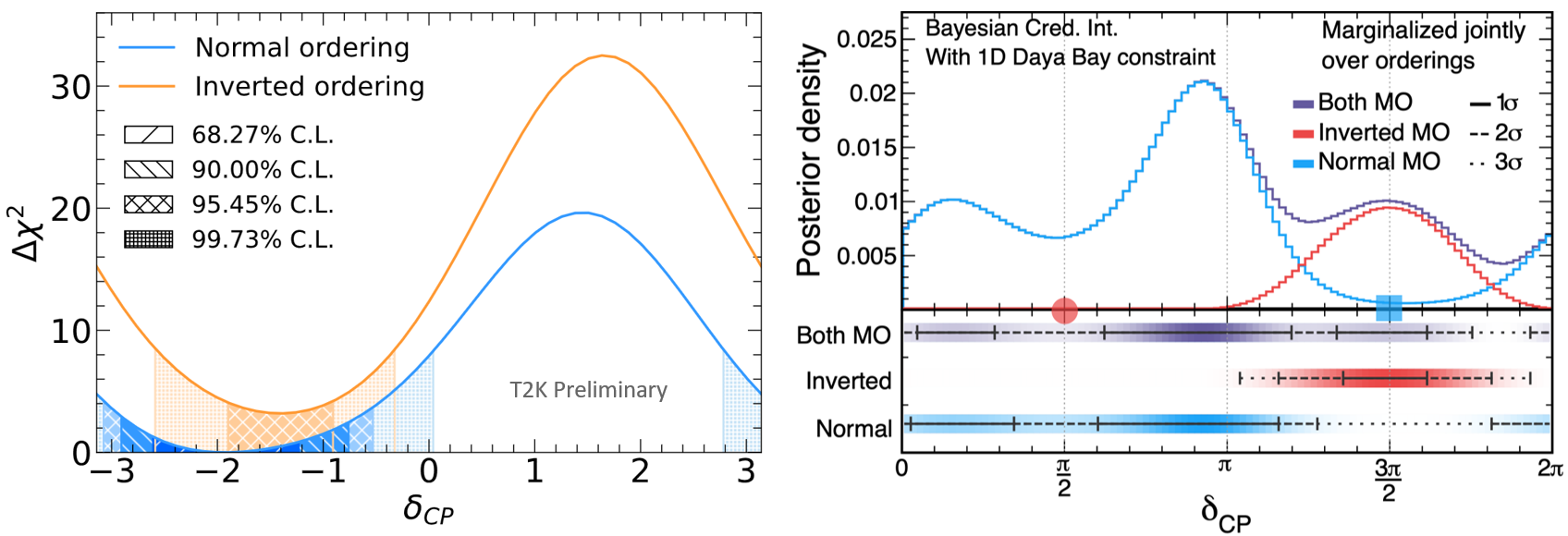}\vspace{-2mm}
\caption{Results from current oscillation experiments. Top: constraints on $|\Delta m^2_{32}|$ and $\sin^2\theta_{23}$, assuming the normal mass ordering, from LBL and atmospheric neutrino experiments. The figure is adapted from Ref.~\cite{t2k-nu2026}, adding IceCube results from Ref.~\cite{icecube-nu2026}. Bottom: The most recent constraints on $\delta_{CP}$ from T2K (left)~\cite{t2k-nu2026} and NOvA (right)~\cite{NOvA:2025tmb}, shown for both mass orderings. The T2K result is shown as $\Delta\chi^2$ with frequentist confidence level intervals indicated, whilst the NOvA result is shown as a posterior density with Bayesian credible intervals. Note also that the two experiments report the full range of $\delta_{CP}$ but over different intervals (-$\pi$ to $\pi$ for T2K and 0 to $2\pi$ for NOvA).\vspace{-5mm}
}
\label{fig:current-results}
\end{figure}

Some of the latest parameter constraints on $|\Delta m^2_{32}|$, $\sin^2\theta_{23}$ and $\delta_{CP}$ for both experiments are shown in Fig.~\ref{fig:current-results}, demonstrating the few-percent constraints or better on the former two. The T2K constraints on $\delta_{CP}$ exclude the CP-conserving hypothesis at the $\sim$95\% confidence level with a preference for a value close to maximising CP-violation. NOvA finds the same preference in the inverted ordering, but prefers a near-CP-conserving value in the normal ordering. Each experiment individually favours the normal ordering at $\sim$80\% posterior probability, but this differing $\delta_{CP}$ preference leaves their joint analysis~\cite{T2K:2025wet}, which finds good compatibility overall, with a very weak preference for the inverted ordering.

\subsection{Complementarity with JUNO and atmospheric neutrino experiments}
\label{sec:complementarity}

Combinations of LBL measurements with those of other experiments can enhance constraints on the oscillation parameters. With the JUNO experiment now having released its first results~\cite{JUNO:2026tap}, the most striking short term opportunity for combination concerns the neutrino mass ordering. 
JUNO, in conjunction with constraints from the Daya Bay experiment~\cite{DayaBay:2012fng}, reports percent-level constraints on $|\Delta m^2_{32}|$ from reactor $\bar\nu_e \to \bar\nu_e$ disappearance, whilst T2K and NOvA report percent-level constraints on the same quantity from muon (anti)neutrino disappearance.
As pointed out in Refs.~\cite{Nunokawa:2005nx,Parke:2024xre}, the value of $|\Delta m^2_{32}|$ inferred from each channel shifts depending on the mass ordering assumed in the fit, by an amount set by the much smaller splitting $\Delta m^2_{21}$, and crucially the shift is a different size for electron and muon (anti)neutrino disappearance.
The correct mass ordering is therefore the one in which the two classes of measurement agree.
Combining them consequently provides sensitivity to the ordering using the high-statistics disappearance channels, without relying on the matter effects which drive the ordering sensitivity of the appearance channels. Current combinations of NOvA and JUNO provide a preference for the normal ordering at 94\% posterior probability~\cite{nova-nu2026}. Future combinations of JUNO with LBL and atmospheric experiments are likely to make statements at the 3$\sigma$ level or more in the next few years~\cite{Parke:2024xre}. 
 
Measurements of atmospheric neutrino oscillations, from Super-Kamiokande (SK)~\cite{Super-Kamiokande:2023ahc}, IceCube~\cite{IceCubeCollaboration:2024ssx} and KM3NeT~\cite{KM3NeT:2024ecf} complement LBL experiments in a different way.
Since atmospheric neutrinos arrive from all directions across a broad energy range, these experiments access a large range of both $L$ and $E_\nu$. Some can provide especially precise constraints on $|\Delta m^2_{32}|$ and $\sin^2\theta_{23}$ at high $E_\nu$, with systematic uncertainties which are only partially shared with those of accelerator experiments.
Their access to high energies and long baselines also give them sensitivity to matter effects, which  contributes to determining the mass ordering.
The joint T2K and SK analysis~\cite{T2K:2024wfn} is a concrete demonstration: by fitting beam and atmospheric samples together with carefully correlated systematic uncertainties, it achieves a sensitivity beyond that of either dataset alone. The latest constraints from atmospheric experiments are included in Fig.~\ref{fig:current-results}, demonstrating that measurements from IceCube are competitive and compatible with those from T2K and NOvA.

\section{Future prospects for long-baseline oscillation measurements}
\label{sec:future}


The next generation of LBL experiments, Hyper-K and DUNE, are due to enter their data-taking phases within the next 2--5 years.
Their configurations are summarised in Tab.~\ref{tab:experiments}.
Hyper-K is in many respects a continuation of T2K.
It uses the same J-PARC beamline, upgraded to a higher beam power, over the same 295~km baseline and at the same off-axis angle, viewed by a water Cherenkov FD of approximately eight times the fiducial mass of SK.
Its sensitivity therefore derives primarily from statistics accumulated rapidly at the first oscillation maximum, where the narrow-band beam concentrates the flux.

By contrast, DUNE is an entirely new experiment using a new beamline at Fermilab, a new 1300~km baseline far detector location, and a new detector technology in the liquid argon time projection chamber (TPC), with a nominal four modules of $\sim 10$~kt deployed in stages.
Its broad-band on-axis flux spans both the first and second oscillation maxima, allowing more sensitivity from the shape of the oscillation pattern across energy. 

Both experiments are accompanied by considerably more capable near-detector suites than those of the current generation. Taken together, the FD sample sizes projected in Tab.~\ref{tab:experiments} provide between one and two orders of magnitude more events than those collected to date, taking their measurements firmly into a regime where control over systematic uncertainties will determine experimental success. 

\subsection{PMNS measurements with DUNE and Hyper-K}
\label{sec:case}
\begin{figure}[t]
\vspace{-7mm}
\centering
\includegraphics[width=0.9\textwidth]{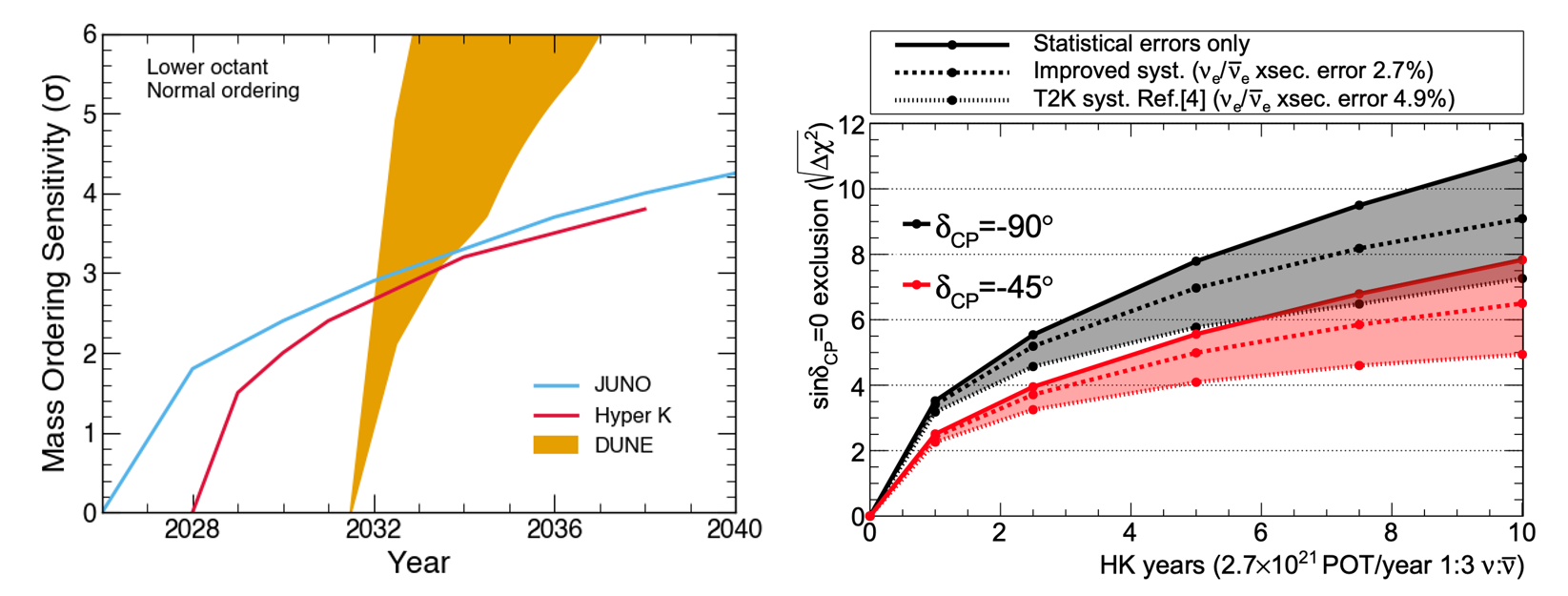}\vspace{-2mm}
\caption{Projected sensitivities of the next generation of experiments to some oscillation properties. Left: the significance with which the neutrino mass ordering can be determined as a function of time, shown separately for JUNO, Hyper-K and DUNE, reproduced from Ref.~\cite{marshall-fnal-colloq2025}, assuming the normal ordering and the lower octant of $\theta_{23}$; the band for DUNE considers variations of $\delta_{CP}$. Right: the significance with which Hyper-K can exclude CP conservation as a function of exposure, for two values of $\delta_{CP}$, assuming a known mass ordering, reproduced from Ref.~\cite{Hyper-Kamiokande:2025fci}. The three curves in each band correspond to statistical uncertainties alone, a projected improved systematic uncertainty, and to a systematic uncertainty previously used by T2K.\vspace{-2mm}}
\label{fig:future-sens}
\end{figure}

The primary physics goals of DUNE and Hyper-K are to characterise the remaining unknown properties of PMNS neutrino oscillations which, as stated in Sec.~\ref{sec:intro}, have important potential implications for baryogenesis, the physics of neutrino masses and cosmology.
The most widely discussed goal concerns CP violation.
A measurement of $\delta_{CP}$ away from $0$ and $\pi$ would establish a new source of CP violation, in a sector where none has yet been observed, and which has only been opened because of the beyond-standard-model discovery that neutrinos have mass.
As discussed in Sec.~\ref{sec:current}, T2K data prefer values of $\delta_{CP}$ close to maximal CP violation.
The overall scale of CP violation can be expressed through the leptonic Jarlskog invariant,\vspace{-2mm}

\begin{equation}
J_{\mathrm{PMNS}} \equiv s_{13} c_{13}^2 s_{12} c_{12} s_{23} c_{23} \sin\delta_{CP},
\label{eq:jarlskog}
\end{equation}

\noindent which parametrises the magnitude of CP violation.
The T2K highest-posterior-density value is $|J_{\mathrm{PMNS}}| \sim 10^{-2}$~\cite{t2k-nu2026}, three orders of magnitude larger than the corresponding quark-sector value, $J_{\mathrm{CKM}} \sim 10^{-5}$~\cite{ParticleDataGroup:2026mpi}.
Leptonic CP violation can be this large not only because of the value of $\delta_{CP}$, but also because the PMNS mixing angles are much larger than their CKM counterparts.
Observing it would strengthen the case for leptogenesis~\cite{Sakharov:1967dj,Fukugita:1986hr}, in which the baryon asymmetry of the Universe originates from CP violation in the decays of the heavy neutrinos predicted by the see-saw mechanism.
Although those decays generally involve additional high-energy CP phases, in some scenarios $\delta_{CP}$ alone can generate the observed asymmetry~\cite{Moffat:2018smo}.
Both Hyper-K and DUNE are well positioned to discover CP violation and to constrain $\delta_{CP}$. Both project 5$\sigma$ discovery potential for more than 60\% of possible $\delta_{CP}$ values~\cite{deBlas:2025gyz}. As shown in Fig.~\ref{fig:future-sens}, in the case of maximal CP violation, Hyper-K may be able to report a discovery within three years of operation. Both experiments project a precision on $\delta_{CP}$ between $6$--$7^\circ$ in the case of CP conservation, and $18$--$20^\circ$ in the case of maximal CP violation~\cite{DUNE:2020jqi, Hyper-Kamiokande:2025fci}. 

Another core motivation for DUNE and Hyper-K is the definitive determination of the neutrino mass ordering, which carries immediate implications for particle physics and cosmology.
Should the ordering prove to be inverted, the effective Majorana mass probed by neutrinoless double beta decay ($0\nu\beta\beta$) is bounded from below at a level largely within reach of the next generation of experiments, so that they may be expected either to observe a signal or to exclude Majorana neutrinos~\cite{Agostini:2022zub}.
Conversely, in the normal ordering the effective Majorana mass may be arbitrarily small.
The ordering likewise sets the floor on the sum of neutrino masses accessible to cosmological surveys, with the inverted ordering implying a larger minimum mass sum than the normal ordering.
Current cosmological bounds within $\Lambda$CDM already lie close to or below the minimum allowed in the normal ordering~\cite{Elbers:2025vlz}, so a determination of the inverted ordering would point to a deficiency in the standard cosmological model. 
Combined with constraints on the absolute neutrino mass scale (e.g. from KATRIN~\cite{KATRIN:2024cdt} or cosmology~\cite{Elbers:2025vlz}), knowledge of the ordering and the measured mass splittings constrain the masses of the individual neutrino mass eigenstates, which themselves are measures of the neutrino Yukawa couplings and/or the dimension-five Weinberg operator~\cite{Weinberg:1979sa}.
DUNE's higher energy and longer baseline give the experiment a large intrinsic sensitivity to the mass ordering, such that, even without input from other experiments, a 5$\sigma$ determination is foreseen within 1 to 4 years of beam operation, depending on the true value of $\delta_{CP}$, as shown in Fig.~\ref{fig:future-sens}. 
For Hyper-K, the shorter baseline and lower energy mean that matter effects are small, so that its sensitivity to the mass ordering relies substantially on its atmospheric neutrino samples and on combination with other experiments, as described in Sec.~\ref{sec:complementarity}.

Finally, there is the question of the specific values of the PMNS parameters.
Present data are consistent with $\sin^2\theta_{23} = 0.5$, which would imply that $\nu_3$ has equal $\nu_\mu$ and $\nu_\tau$ components, and with $|\sin\delta_{CP}| = 1$. Together, these would maximise $J_{\mathrm{PMNS}}$ for the measured values of $\theta_{12}$ and $\theta_{13}$.
This combination is a prediction of $\mu$--$\tau$ reflection symmetry, under which the neutrino mass matrix is invariant under the exchange of $\nu_\mu$ and $\nu_\tau$ combined with CP conjugation~\cite{Xing:2015fdg}.
Both Hyper-K and DUNE project constraints on $\Delta m^2_{32}$ and $\sin^2\theta_{23}$ at the sub-percent level, sufficient to exclude maximal mixing for all but a narrow range of true values around $\sin^2\theta_{23} = 0.5$~\cite{DUNE:2020jqi, Hyper-Kamiokande:2025fci}.

\subsection{Beyond the PMNS paradigm}
\label{sec:beyond}

With sufficient control over systematic uncertainties (the topic of Sec.~\ref{sec:syst}), the very large statistics available to Hyper-K and DUNE, alongside their planned control over systematic uncertainties, may allow a reframing of what oscillation experiments measure. Rather than fitting FD event rates (Eq.~\ref{eq:ratesFD})  to obtain PMNS parameters, they may be able to precisely infer the FD oscillation probabilities directly, as a function of true neutrino energy at their fixed baselines.
In vacuum, standard three-flavour oscillations depend on $L$ and $E_\nu$ only through the ratio $L/E_\nu$.
Departures from this scaling arise from matter effects, which grow with $E_\nu$, and from most proposed new physics, such as non-standard interactions (NSI), which scale like the matter potential, or decoherence and Lorentz-invariance violation, which carry different powers of $E_\nu$.
At a single baseline, such effects can often be partially absorbed into shifted values of the PMNS parameters; the degeneracy between NSI and $\delta_{CP}$ or the mass ordering is a well-known example~\cite{Farzan:2017xzy}.
Hyper-K and DUNE operate at similar $L/E_\nu$, but at very different $L$ and $E_\nu$: Hyper-K is mostly free of matter effects, whereas they are large at DUNE.
A comparison of the oscillation probability inferred by the two experiments therefore provides a test that is difficult to perform with either experiment alone.
These tests are further strengthened by measurements in other channels and at other baselines and energies, from atmospheric neutrinos, neutrino telescopes and JUNO, which together also enable tests of the unitarity of the PMNS matrix~\cite{Parke:2015goa}.

Whilst no clearly compelling theoretical framework predicts a deviation from the PMNS paradigm at some definite scale, there is motivation to search for one from the intrinsic sensitivity of oscillation experiments to small effects~\cite{Murayama:2013cua}. 
DUNE and Hyper-K use GeV scale beams to constrain $\Delta m^2_{32} \approx 2.5\times10^{-3}$~eV$^2$ with sub-percent precision.
This sensitivity stems from the fact that neutrino mass state energy splittings of order $\Delta m^2/2E_\nu \sim 10^{-12}$~eV result in $\mathcal{O}(1)$ phase differences at the far detector.
The same mechanism already makes these experiments sensitive to the Earth's matter potential, $V_{CC}  \sim 10^{-13}$~eV.
Any new physics that alters the evolution of these phases at a comparable level, over baselines approaching a continental scale, could therefore produce a measurable deviation from the PMNS expectation.

\section{Systematic uncertainties: present and future}
\label{sec:syst}

Reaching the ultimate precision of DUNE and Hyper-K requires the flux, cross section and detector response in Eq.~\ref{eq:ratesFD} to be understood at the level of the statistical precision the experiments project: 1--3\%. Even after the ND fit, current neutrino oscillation experiments carry a total systematic uncertainty on FD event rates at the level of $\sim 3.5-5\%$,  which is dominated by modelling of neutrino interaction cross sections with the nuclei inside experiments' FDs. Modelling these processes from first principles is very complicated as they are sensitive to a plethora of many-body nuclear effects. Since the ND and FD are sensitive to cross sections averaged over their respective acceptances and fluxes -- modified by $P$ at the FD --, which are not identical, cross section models are needed to extrapolate constraints between them. Consequently, more data at the Hyper-K and DUNE ND will not automatically shrink the cross-section modelling systematic uncertainties as they will quickly become limited by the uncertainty on the extrapolation between ND and FD~\cite{Dolan:2026nlr}. 

Movable near detectors (PRISM) that can sample multiple neutrino energy spectra~\cite{nuPRISM:2014mzw, DUNE:2020jqi, Hyper-Kamiokande:2025fci} are a key part of the DUNE and Hyper-K strategy to address these uncertainties, but developments in neutrino interaction theory and neutrino interaction event-generators, alongside a continued dedicated campaign of lepton-nucleus interaction measurements, possibly including new facilities such as nuSCOPE~\cite{Acerbi:2025wzo}, will be necessary to allow the experiments to reach their ultimate precision~\cite{Dolan:2026nlr}.  

\section{Summary}
\label{sec:summary}

Long-baseline neutrino oscillation experiments are confronting some of the most significant open questions in particle physics.
T2K and NOvA, combined with reactor and atmospheric neutrino measurements, now constrain $|\Delta m^2_{32}|$ and $\sin^2\theta_{23}$ at the few-percent level and have begun to probe the two remaining unknowns of the PMNS paradigm.
Present data exclude CP conservation at around the 95\% confidence level and generally favour the normal mass ordering, but neither conclusion is yet decisive.
Combinations with JUNO offer the most immediate prospect of progress, and are likely to deliver statements on the mass ordering at the $3\sigma$ level within the next few years.

Hyper-K and DUNE, due to begin operation within the next 2--4 years, will provide one to two orders of magnitude more data.
The primary goals of the two experiments are to: to discover or exclude leptonic CP violation, to determine the mass ordering definitively, and to make precision measurements of all PMNS parameters.
An additional goal is to search for deviations from the PMNS paradigm, for which comparisons between the two experiments, operating at very different $L$ and $E_\nu$, will be especially valuable. 

Whether either goal is reached depends on systematic uncertainties, which are dominated by neutrino interaction modelling and are projected to exceed the statistical precisio of next generation experiments.
Addressing them will require not only the near-detector capabilities now being built, but a sustained effort across neutrino interaction theory, event generators and dedicated lepton-nucleus cross-section measurements.

\begingroup
\footnotesize
\setlength{\bibsep}{0pt plus 0.1ex}  
\bibliographystyle{JHEP}
\bibliography{refs}
\endgroup

\end{document}